\documentclass[conference,10pt]{IEEEtran}
\IEEEoverridecommandlockouts

\usepackage{amsmath,amssymb,amsfonts}
\usepackage{graphicx}
\usepackage{textcomp}
\usepackage{amsmath}
\usepackage{booktabs} 
\usepackage{multirow}
\usepackage{makecell}
\usepackage{adjustbox}
\usepackage[most]{tcolorbox}      
\tcbuselibrary{listings,skins,breakable}
\usepackage{listings}  
\usepackage{hyperref}       
\usepackage{url}  
\usepackage{setspace}
\usepackage{booktabs}       
\usepackage{amsfonts}       
\usepackage{nicefrac}       
\usepackage{microtype}      
\usepackage{xcolor}         
\usepackage{algorithm}
\usepackage{algpseudocode}
\usepackage{amsmath}
\usepackage{tikz}
\newcommand*\circled[1]{\tikz[baseline=(char.base)]{
            \node[shape=circle,draw,inner sep=0.5pt] (char) {#1};}}
\usepackage{orcidlink}
\usepackage{comment}
\usepackage{amssymb}
\usepackage{braket}
\usepackage{xcolor}
\usepackage[font=scriptsize,skip=0pt]{caption}
\usepackage{cleveref}
\usepackage{setspace}
\def\BibTeX{{\rm B\kern-.05em{\sc i\kern-.025em b}\kern-.08em
    T\kern-.1667em\lower.7ex\hbox{E}\kern-.125emX}}

\usepackage{enumitem}
\usepackage{hyperref}
\setlist[itemize]{leftmargin=*}%
\setlist[enumerate]{leftmargin=*}%

\usepackage{tikz} 
\usetikzlibrary{arrows.meta,positioning,fit,calc}

\newcommand{\rpoint}[1]{\circled{{\fontfamily{pcr}\selectfont\footnotesize{#1}}}}

\usepackage[most]{tcolorbox}
\usepackage{hyperref}
\usepackage{cleveref}

\newtcolorbox[auto counter, number within=subsection]{mybox}[2][]{%
  enhanced,
  colback=black!3!white,
  colframe=black!90!black,
  breakable,
  left=0.5pt, right=0.5pt, top=0.5pt, bottom=0.5pt,
  boxsep=0.5pt, boxrule=0.5pt,
  title=Box~\thetcbcounter\ -- #2,
  label type=mybox,
  #1
}

\crefname{mybox}{Box}{Boxes}
\Crefname{mybox}{Box}{Boxes}

\usepackage[compact]{titlesec}
\usepackage{stfloats}

\titlespacing\section{0pt}{0.4\baselineskip}{0.25\baselineskip}
\titlespacing\subsection{0pt}{0.25\baselineskip}{0.15\baselineskip}
\titlespacing\subsubsection{0pt}{0.2\baselineskip}{0.15\baselineskip}

\usepackage{fancyhdr,lipsum}
\fancypagestyle{firstpage}{
  \fancyhf{}
  \fancyhead[C]{To appear at the IEEE/ACM Design, Automation and Test in Europe Conference (DATE), Dresden, Germany, March 2027.}
  \fancyfoot[C]{\thepage}
}

\begin{document}
\pagestyle{plain}
\bstctlcite{mybstctl}

\title{EnsembleCut: A Hierarchical Execution Framework for Resource-Constrained Heterogeneous Quantum Ensembles\\
\vspace{-20pt}
}

\author{\IEEEauthorblockN{Alberto Marchisio\IEEEauthorrefmark{3}, Muhammad Kashif\IEEEauthorrefmark{4}\IEEEauthorrefmark{2}, Muhammad Shafique\IEEEauthorrefmark{4}\IEEEauthorrefmark{2}}

\IEEEauthorblockA{\IEEEauthorrefmark{3}
\normalsize SDU Microelectronics, Institute of Mechanical and Electrical Engineering, University of Southern Denmark, Odense, Denmark\\}
\IEEEauthorblockA{\IEEEauthorrefmark{4} \normalsize eBrain Lab, Division of Engineering, New York University Abu Dhabi, PO Box 129188, Abu Dhabi, UAE\\}
\IEEEauthorblockA{\IEEEauthorrefmark{2} \normalsize Center for Quantum and Topological Systems, NYUAD Research Institute, New York University Abu Dhabi, UAE\\
Emails: chisio@sdu.dk, muhammadkashif@nyu.edu, muhammad.shafique@nyu.edu}
\vspace{-30pt}
}

\maketitle
\thispagestyle{firstpage}

\begin{spacing}{0.94}
\begin{abstract}

Near-term noisy intermediate-scale quantum (NISQ) processors are constrained by limited qubit capacity, connectivity, and coherence, preventing the execution of large quantum neural networks (QNNs) on a single device. Meanwhile, chiplet-based quantum architectures are becoming practical, as
exemplified by Rigetti's modular multi-chip quantum processors. This work presents \textsc{EnsembleCut}, a hierarchical execution framework for heterogeneous multi-chiplet quantum systems that combines ensemble learning, intra-model circuit cutting, and pipelined execution to scale QNN inference beyond the resource limits of individual quantum processors. The proposed framework maps each ensemble model to a dedicated quantum chiplet, partitions each model into resource-compliant subcircuits, and executes them through a pipelined workflow that improves throughput while preserving prediction accuracy. Experimental evaluation on the MNIST, Fashion-MNIST, and Digits (typical benchmarks for QNNs) using ideal simulation, hardware-calibrated IBM noisy backends, and real IBM Quantum hardware demonstrates that \textsc{EnsembleCut} executes larger logical QNNs under strict qubit constraints, achieves up to $8\%$ higher classification accuracy, and achieves up to $8.9\times$ speedup improvement over conventional sequential execution under our hardware-calibrated analytical timing model. These results demonstrate the feasibility and competitive performance of combining heterogeneous quantum resources, intra-model circuit cutting, and ensemble execution, motivating future system design research on distributed quantum system execution and resource partitioning.

\end{abstract}

\begin{IEEEkeywords}
Quantum machine learning, hybrid quantum-classical neural networks, quantum circuit cutting, hardware-software co-design, quantum chiplets, ensemble learning.
\end{IEEEkeywords}

\section{Introduction}

Despite their continuous progress toward larger and more capable hardware platforms, current noisy intermediate-scale quantum (NISQ) processors remain fundamentally constrained by limited qubit capacity, sparse connectivity, finite coherence time, and imperfect gate fidelities~\cite{Preskill_2018arxiv_QC_NISQ_era}. These limitations restrict the width and depth of quantum circuits that can be executed reliably and are particularly challenging for quantum neural networks (QNNs), whose logical resource requirements can exceed the capacity of available devices~\cite{jeng2025modular}. Although larger monolithic processors continue to be developed, scaling them becomes increasingly difficult because fabrication variability, frequency allocation, calibration complexity, and error management all grow with system size~\cite{smith2022scaling}.

Inspired by the evolution of classical integrated systems, modular quantum architectures based on multiple chiplets have recently emerged as a promising direction for scalable quantum computing \cite{lu2025quantumchiplet,badawi2025chiplet,laracuente2025modeling}. Chiplet-based quantum architectures are already emerging in commercial systems, with Rigetti's \textit{Cepheus-1-108Q} integrating twelve interconnected 9-qubit chiplets into a 108-qubit modular quantum processor~\cite{rigetti2026cepheus}. Instead of relying on a single large processor, such architectures compose multiple independently controlled quantum modules into a larger computational system. However, increasing aggregate system capacity does not remove the local resource constraint, as a logical circuit may still require more qubits than are available within an individual chiplet. Circuit cutting provides a valid mechanism for bridging this resource gap by decomposing a logical circuit into smaller subcircuits that satisfy the available qubit budget~\cite{peng2020simulating,tang2021cutqc}. 

Table~\ref{tab:motivation_scaling} quantifies the resource mismatch using the two-layer QNN architecture considered in this work. Under a fixed 5-qubit chiplet budget, the uncut 5-qubit model requires a single circuit with five encoding and measurement operations. Increasing the logical width to 8-12 qubits makes direct execution infeasible on the same chiplet, whereas intra-model circuit cutting restores feasibility without increasing the 5-qubit physical budget. This comes at an execution cost, since an $8$-$5$ cut requires four subcircuits and 20 encoding/measurement operations, while a $12$-$5$ cut requires six subcircuits and 30 encoding/measurement operations. Meanwhile, the logical QNN grows from 10 to 24 rotation gates and CNOTs. Thus, circuit cutting exchanges \emph{peak qubit demand} for additional subcircuit executions and measurement/encoding overhead, motivating an execution architecture that can exploit multiple chiplet resources to mitigate this growing workload.

\begin{table}[t]
\centering
\caption{Scaling analysis for 2-layer basic entangled QNNs executed under a fixed 5-qubit chiplet budget. Circuit cutting enables larger logical models at the cost of additional subcircuits and encoding/measurement operations.}
\label{tab:motivation_scaling}
\setlength{\tabcolsep}{5pt}
\begin{adjustbox}{max width=\linewidth}
\begin{tabular}{lrrrrrr}
\toprule
\textbf{Configuration} &
\textbf{Logical} &
\textbf{Sub-} &
\textbf{Encoding} &
\textbf{Rotation} &
\textbf{CNOT} &
\textbf{Meas.} \\
&
\textbf{Qubits} &
\textbf{circuits} &
\textbf{Ops} &
\textbf{Gates} &
\textbf{Gates} &
\textbf{Ops} \\
\midrule
5 qubits (uncut) & 5  & 1 & 5  & 10 & 10 & 5  \\
8--5 cut         & 8  & 4 & 20 & 16 & 16 & 20 \\
9--5 cut         & 9  & 5 & 25 & 18 & 18 & 25 \\
10--5 cut        & 10 & 5 & 25 & 20 & 20 & 25 \\
11--5 cut        & 11 & 6 & 30 & 22 & 22 & 30 \\
12--5 cut        & 12 & 6 & 30 & 24 & 24 & 30 \\
\bottomrule
\end{tabular}
\end{adjustbox}
\end{table}



While circuit cutting addresses the local qubit-capacity constraint, it does not by itself exploit the availability and heterogeneity of multiple quantum chiplets. Towards this, quantum ensemble learning combines independently trained models to improve predictive performance~\cite{schuld2018quantum}. However, existing ensemble approaches generally do not consider cut-aware execution across heterogeneous chiplet resources. \textit{Circuit cutting and quantum ensemble learning have therefore largely evolved independently, leaving their integration with multi-chiplet execution comparatively underexplored.}

\begin{figure}[t]
    \centering
    \includegraphics[width=\linewidth]{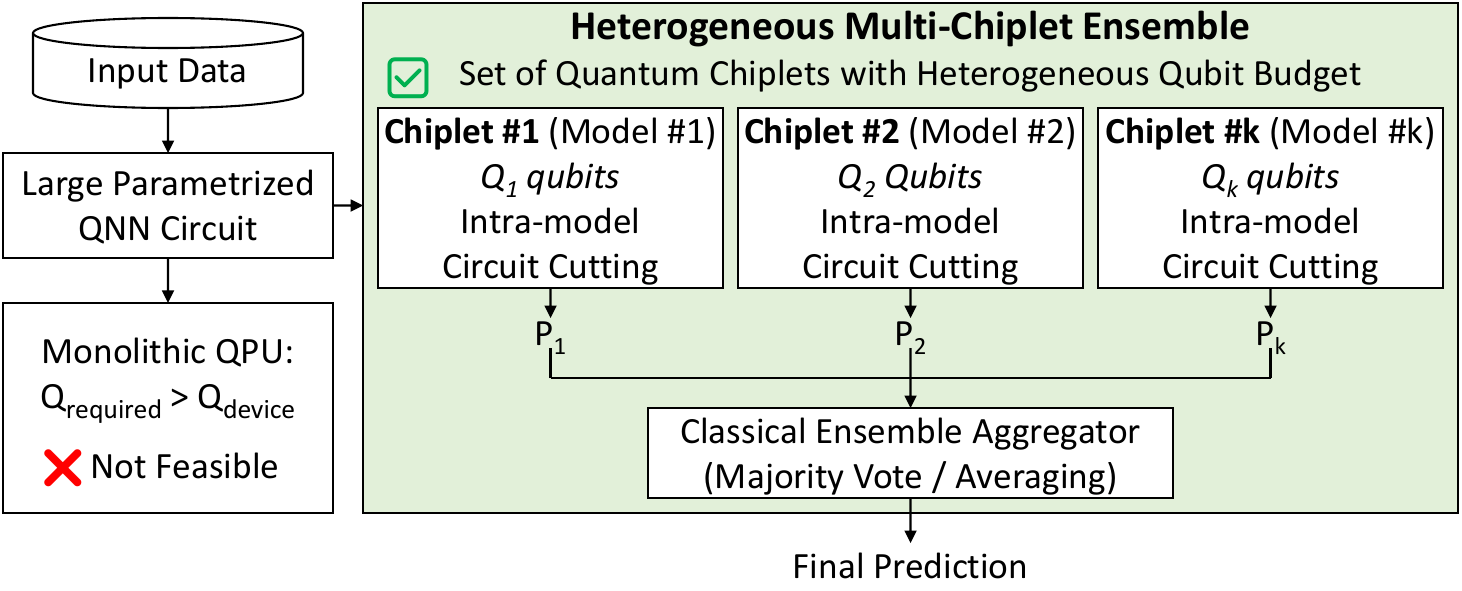}
    \caption{Heterogeneous quantum chiplet ensemble: each chiplet runs one cut-aware QNN; circuit cutting is applied \emph{within} each model to satisfy per-chiplet qubit limits, and predictions are aggregated to avoid coherent inter-chip links.}
    \label{fig:EnsembleCut_architecture}
\end{figure}

This paper approaches this problem from a hardware-software co-design perspective. Instead of scaling individual quantum processors, the proposed \textsc{EnsembleCut} framework introduces a hierarchical execution model in which each ensemble member is assigned to one quantum chiplet, while the cut-generated subcircuits of that model are executed on the quantum chips composing the assigned chiplet. This organization enables larger logical QNNs to execute under strict resource constraints while exploiting the computational capabilities of multi-chiplet systems. The overall workflow of the proposed framework is illustrated in Fig.~\ref{fig:EnsembleCut_architecture}.

Across three image-classification benchmarks evaluated using ideal, hardware-calibrated noisy, and real IBM backends, \textsc{EnsembleCut} achieve up to $8\%$ higher accuracy and up to $8.9\times$ higher pipeline throughput than the corresponding single-model baselines while enabling
logical QNNs beyond individual chiplet capacities. The main contributions of this work are summarized as follows:

\begin{itemize}[nosep]
    \item We propose \textsc{EnsembleCut}, a hardware-software co-design framework for heterogeneous quantum chiplet architecutres, where each ensemble model is assigned to one quantum chiplet and each cut-generated subcircuit is executed on a dedicated homogeneous quantum chip.

    \item We develop a hierarchical execution methodology that coordinates one-model-per-chiplet ensemble deployment, intra-model circuit cutting, one-subcircuit-per-chip execution, and pipelined organization for resource-constrained quantum machine learning.

    \item We experimentally validate the framework on ideal simulators, hardware-calibrated IBM noisy backends, and real IBM Quantum hardware, where the evaluated \textsc{EnsembleCut} configurations achieve up to $8\%$ higher accuracy than the corresponding single-model baselines.
\end{itemize}

\section{Background and Related Work}

\subsection{Resource-Constrained Quantum Systems}

Current NISQ processors remain limited by qubit capacity, connectivity, coherence, and operation fidelity, restricting the circuits that can be executed reliably~\cite{Preskill_2018arxiv_QC_NISQ_era, kjaergaard2020superconducting, cross2019validating}. Scaling monolithic processors further introduces fabrication, calibration, and frequency-allocation challenges~\cite{smith2022scaling, zhang2022high}. Modular and chiplet-based architectures provide an alternative by composing smaller quantum processing units into larger systems~\cite{smith2022scaling, monroe2014large, niu2023low}. However, heterogeneous modular systems introduce system-level challenges in workload decomposition, resource assignment, communication, and execution organization across devices with different capabilities~\cite{stein2023hetarch, ang2024arquin, ferrari2023modular}. \textit{This motivates execution methodologies that account for both hardware heterogeneity and per-device resource constraints.}

\subsection{Circuit Cutting for Resource-Constrained Execution}

Circuit cutting executes logical circuits beyond a device's qubit capacity by decomposing them into smaller subcircuits whose outputs are reconstructed classically~\cite{peng2020simulating, tang2021cutqc, perlin2021quantum}. Wire- and gate-cutting methods implement this decomposition using local measurement and preparation operations or quasiprobabilistic decompositions of nonlocal gates~\cite{mitarai2021constructing, piveteau2023circuit, brandhofer2023optimal, herzog2025joint}. As a result, circuit cutting trades reduced quantum-resource requirements for additional classical reconstruction and computation overhead that generally increases with the number of cuts~\cite{schmitt2025cutting, shehzad2024automated}.

Prior work has optimized cut placement, reconstruction, mapping, and distributed execution~\cite{tang2022scaleqc, kan2024scalable, dou2025larqucut}, while other approaches have investigated circuit cutting for trainable QNNs and distributed QNN training~\cite{marchisio2025cutting, singh2026distributedestimator}. These approaches primarily address the decomposition, execution, or training of individual logical quantum models. In contrast, \textsc{EnsembleCut} targets the deployment of multiple independently trained QNNs across heterogeneous resource-constrained chiplets. Circuit cutting is applied independently within each ensemble member, while chip-level pipelining enables overlapping execution across successive inference samples. Thus, \textit{the contribution lies in the hierarchical integration of ensemble deployment, resource-aware circuit cutting, and pipelined execution}.

\subsection{Ensemble Learning on Heterogeneous Quantum Hardware}

Ensemble learning combines multiple predictors to improve generalization and reduce prediction variance~\cite{dietterich2000ensemble, sagi2018ensemble}. While this principle is well established in classical machine learning, its application to QNNs has only recently started to receive attention. Quantum ensemble methods initially considered classifiers represented and evaluated through quantum superposition~\cite{schuld2018quantum}, while more recent approaches train multiple QNNs and combine their outputs through bagging, boosting, voting, or weighted aggregation~\cite{leal2021training, incudini2023resource, macaluso2024efficient, chen2025quantum, tolotti2025weighted}. These methods have demonstrated improvements in accuracy, trainability, resource use, and resilience to quantum hardware noise~\cite{incudini2023resource, friedrich2024quantum}. Prior work has also investigated cooperative QNN execution across multiple quantum devices with different capacities~\cite{wu2022wpscalable}. Nevertheless, existing ensemble and distributed-QNN approaches generally do not combine one-model-per-chiplet ensemble execution with intra-model circuit cutting and chip-level pipelining. \textsc{EnsembleCut} integrates these components within a hierarchical execution framework.

\section{EnsembleCut Framework}

\begin{figure*}[t]
\centering
\includegraphics[width=.9\textwidth]{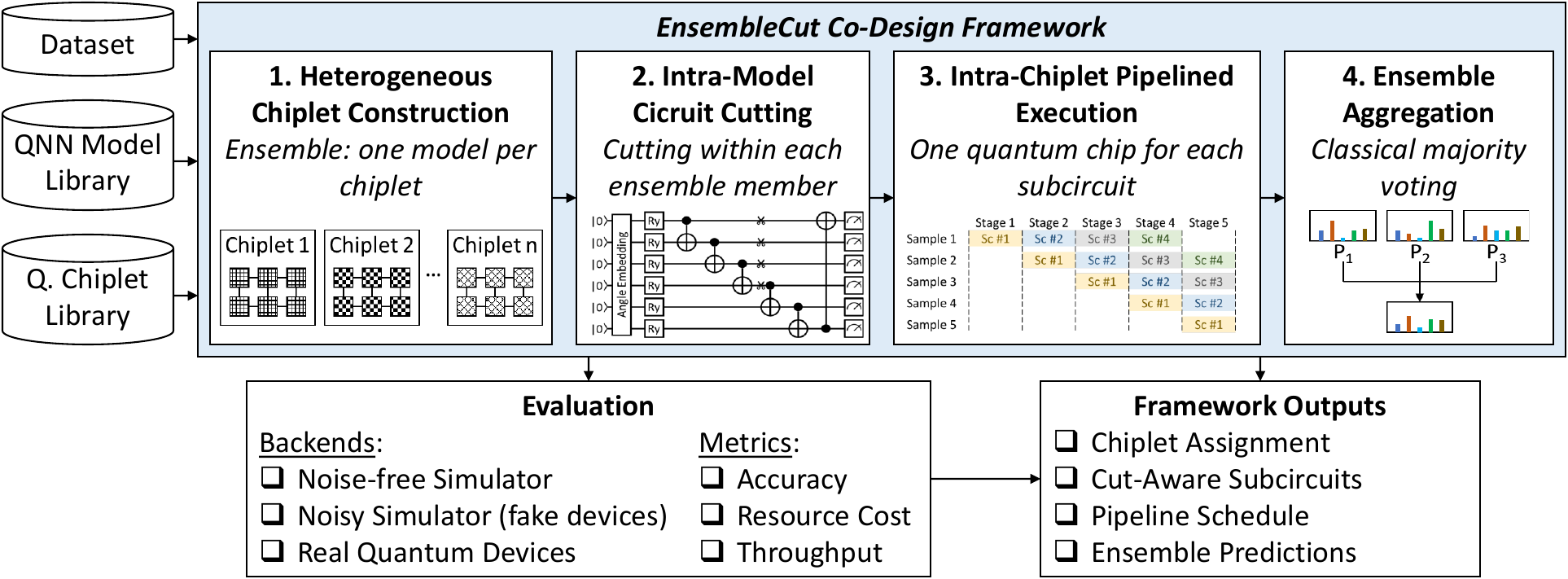}
\caption{Overview of the proposed \textsc{EnsembleCut} framework. Given a dataset, a library of logical QNNs, and the available multi-chiplet hardware, the framework constructs an ensemble, partitions each model through intra-model circuit cutting, maps cut-generated subcircuits onto homogeneous quantum chips within their assigned chiplets, executes the resulting workload through the proposed pipeline, reconstructs the individual model predictions via classical stitching, and finally aggregates the ensemble outputs to produce the final prediction. The generated deployment is evaluated in terms of classification accuracy, resource overhead, latency, and throughput.}
\label{fig:methodology}
\end{figure*}

Figure~\ref{fig:methodology} summarizes the end-to-end \textsc{EnsembleCut} workflow. Given candidate QNN models and available chiplet resources, the framework constructs a heterogeneous ensemble, applies intra-model circuit cutting, executes the resulting subcircuits through a chip-level pipeline, and classically aggregates the model predictions. These mechanisms address complementary limitations: circuit cutting enables larger logical QNNs to execute under limited physical qubit budgets, while heterogeneous ensemble learning combines independently trained models with different resource requirements to improve predictive performance. Chip-level pipelining further improves inference throughput by overlapping subcircuit execution across successive input samples.

\subsection{Hierarchical Ensemble Construction}

\textsc{EnsembleCut} organizes execution at three levels: ensemble models, quantum chiplets, and quantum chips. A \emph{quantum chiplet} is defined as a logical grouping of independently controlled quantum chips assigned to one ensemble model. These chips communicate only through classical channels, without requiring quantum interconnects or coherent inter-chip operations. Each independently trained ensemble member is assigned to one chiplet according to its qubit budget. Chiplets may be heterogeneous, while the quantum chips within each chiplet share the same hardware characteristics.

Circuit cutting is applied independently \emph{within} each ensemble member, according to the resource limit of its assigned chiplet. The circuit cutting procedure follows the methodology described in~\cite{marchisio2025cutting} for determining cut locations, generating resource-compliant subcircuits, and reconstructing their outputs through classical post-processing. Each resulting cut-generated subcircuit is mapped to one quantum chip, forming a one-subcircuit-per-chip organization. Subcircuit measurement results are classically combined to reconstruct each model prediction, and the ensemble predictions are aggregated classically. Thus, unlike distributed cutting of a single logical circuit, the ensemble members remain independent and do not require inter-chiplet communication.

\subsection{Cut-Aware Pipeline Execution}

\begin{figure}[t]
\centering
\includegraphics[width=\linewidth]{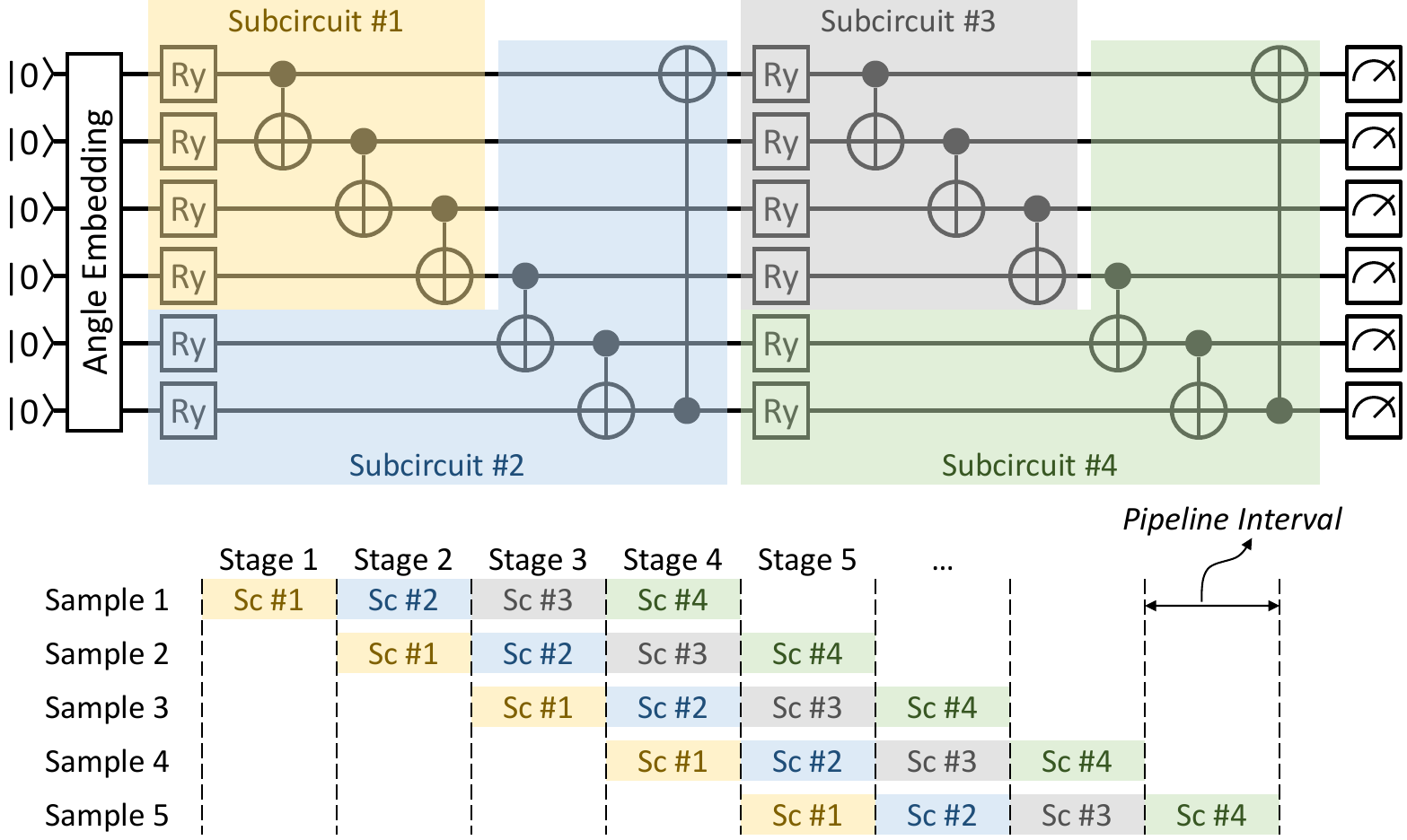}
\caption{Cut-aware pipeline execution. Each ensemble model is assigned to one quantum chiplet and decomposed into resource-compliant subcircuits. Every cut-generated subcircuit is executed on a dedicated homogeneous quantum chip. While each sample traverses all stages sequentially, different samples occupy different stages simultaneously, enabling pipeline parallelism and increased throughput.}
\label{fig:pipeline}
\end{figure}

Within each chiplet, the $K$ cut-generated subcircuits form a $K$-stage pipeline, with one subcircuit mapped to each homogeneous quantum chip, as shown in Fig.~\ref{fig:pipeline}. Each sample traverses all stages sequentially, while successive samples occupy different stages concurrently, increasing steady-state throughput without changing the logical execution order.

\begin{figure}[t]
\begin{algorithm}[H]
\caption{Pipeline timing computation for a single quantum chiplet}
\label{alg:pipeline}
\footnotesize
\begin{algorithmic}[1]

\Require Cut-generated subcircuits
$\{\mathcal{C}_1,\ldots,\mathcal{C}_K\}$

\Ensure
$T_{\mathrm{interval}}$,
$\Theta$,
$T_{\mathrm{seq}}$,
$S_{\mathrm{pipeline}}$

\For{$i=1,\ldots,K$}

    \State Transpile subcircuit $\mathcal{C}_i$.

    \State Extract from backend calibration: gate durations, gate error rates, coherence times, readout errors.

    \State Compute gate execution time
    \[
    T_i^{(\mathrm{gate})}
    \leftarrow
    T_i^{(1q)}
    +
    T_i^{(2q)}
    +
    T_i^{(\mathrm{meas})}
    \]
    where $T_i^{(1q)}$ and $T_i^{(2q)}$ refer to the execution of 1-qubit and 2-qubit gates, respectively, and $T_i^{(\mathrm{meas})}$ is the measurement time.

    \State  Estimate the stage failure probability $p_i^{(\mathrm{fail})}$ from gate errors and decoherence
    \[
    p_{i}^{(\mathrm{fail})}
\leftarrow
1-
\left(
1-p_{i}^{(\mathrm{gate})}
\right)
\left(
1-p_{i}^{(\mathrm{decoh})}
\right).
    \]

    \State Compute retry-adjusted execution time
    \[
    T_i^{(\mathrm{quant})}
    \leftarrow
    \frac{
    T_i^{(\mathrm{gate})}
    }{
    1-p_i^{(\mathrm{fail})}
    }
    \]

    \State Compute communication latency
    \[
    T_i^{(\mathrm{comm})}
    \leftarrow
    T_i^{(\mathrm{ser})}
    +
    L_i
    +
    \frac{S_i}{B_i}
    +
    T_i^{(\mathrm{deser})}
    \]
    where $L_i$ is the communication latency, $S_i$ the intermediate payload size, and $B_i$ the effective bandwidth.

    \State Compute stage service time
    \[
    T_i^{(\mathrm{stage})}
    \leftarrow
    T_i^{(\mathrm{quant})}
    +
    T_i^{(\mathrm{comm})}
    \]

\EndFor

\State Compute pipeline interval and throughput $\Theta$
\[
T_{\mathrm{interval}}
\leftarrow
\max_i
T_i^{(\mathrm{stage})}\ ,\ 
\Theta
\leftarrow
\frac{1}{T_{\mathrm{interval}}}
\]

\State Compute sequential execution time
\[
T_{\mathrm{seq}}
\leftarrow
\sum_i
T_i^{(\mathrm{stage})}
\]

\State Compute pipeline speedup
\[
S_{\mathrm{pipeline}}
\leftarrow
\frac{
T_{\mathrm{seq}}
}{
T_{\mathrm{interval}}
}
\]

\end{algorithmic}
\end{algorithm}
\end{figure}

To evaluate the performance of each single quantum chiplet, Algorithm~\ref{alg:pipeline} profiles every pipeline stage after transpilation and computes its service time using calibrated hardware characteristics. The resulting stage execution times are subsequently combined to compute the pipeline interval, throughput, sequential execution time, and pipeline speedup over sequential execution. Each cut-generated subcircuit defines one pipeline stage. Consequently, a chiplet containing $K$ quantum chips forms a $K$-stage pipeline, where stage $i$ executes subcircuit $\mathcal{C}_i$. While every input sample traverses all stages in sequence, different samples simultaneously occupy different stages, allowing the pipeline to overlap execution across successive inference requests.

The algorithm profiles every cut-generated subcircuit after transpilation using the calibrated characteristics of the target backend. For each pipeline stage, the model computes the gate execution time, retry-adjusted quantum execution time, communication latency, and total stage service time. The service times of all stages are subsequently combined to compute the pipeline filling latency, steady-state execution interval, makespan for a stream of input samples, and the pipeline speedup over sequential execution.

The first-sample latency is $T_{\mathrm{seq}}=\sum_i T_i^{(\mathrm{stage})}$, whereas steady-state execution produces one completed inference every $T_{\mathrm{interval}}=\max_i T_i^{(\mathrm{stage})}$. Therefore, with balanced stage times, the pipeline speedup approaches the number of stages.

\section{Experimental Evaluation}

We evaluate \textsc{EnsembleCut} along four dimensions to address the following research questions:

\begin{itemize}[leftmargin=*,nosep]
    \item \textbf{RQ1 (Architectural Feasibility):} Can \textsc{EnsembleCut} execute logical QNNs that exceed the qubit capacity of individual quantum chiplets while maintaining resource-compliant execution?

    \item \textbf{RQ2 (Prediction Performance):} How does the prediction accuracy of the evaluated heterogeneous cut ensemble models compare with single-model, cut-aware, and uncut ensemble configurations?

    \item \textbf{RQ3 (Pipeline Execution Efficiency):} Can the proposed pipelined execution model effectively mitigate the execution overhead introduced by circuit cutting while sustaining high throughput on heterogeneous quantum devices?

    \item \textbf{RQ4 (Learning Behavior):} How do the proposed heterogeneous chiplet ensembles converge across ideal, hardware-calibrated noisy, and real IBM Quantum execution environments?
\end{itemize}

\subsection{Experimental Setup}

Experiments are conducted on three 10-class image classification benchmarks, MNIST~\cite{MNIST}, Fashion-MNIST~\cite{xiao2017fashionmnistnovelimagedataset}, and Digits~\cite{Alpaydin_1998UCI_DigitsDataset}. For each benchmark, we compare conventional QNNs, cut-aware QNNs, and the proposed \textsc{EnsembleCut} configurations, where each ensemble member is assigned to a dedicated quantum chiplet with an independent qubit budget ($Q_i < Q_{\mathrm{logical}}$). Every model employs the same hybrid architecture consisting of a classical dimensionality reduction stage, two parameterized $R_y$ with basic entangling layers, and a softmax classifier, while circuit cutting is applied internally to each ensemble member to satisfy the available chiplet resources.

The framework is implemented using PennyLane~\cite{Bergholm_2018arxiv_PennyLane} with TensorFlow/Keras and executed on an NVIDIA RTX~4090 GPU. Training uses the Adam optimizer for 50 epochs with a batch size of 32 and a learning rate of 0.01. Inputs are split into 80\%/20\% training/test samples. All ensemble members receive the same input samples and are initialized independently. Each member produces a class-probability vector, and the ensemble prediction is obtained by majority voting. All reported accuracies represent the average of five independent runs.

To evaluate both ideal and realistic execution scenarios, three execution environments are considered: (i)~noiseless simulation using the \texttt{lightning.gpu} backend (1024 shots), (ii)~hardware-calibrated noisy simulation using heterogeneous IBM FakeBackend models (\texttt{FakeAthensV2}, \texttt{FakeManilaV2}, and \texttt{FakeCasablancaV2}) using 128 shots, and (iii)~real IBM Quantum processors (\texttt{ibm\_miami}, \texttt{ibm\_fez}, and \texttt{ibm\_aachen}) using 128 shots. IBM Quantum hardware is used for inference only, while the corresponding models are trained using the \texttt{FakeMiami}, \texttt{FakeFez}, and \texttt{FakeAachen} backends, respectively. For the real-device evaluation, models are trained using the corresponding hardware-calibrated \texttt{FakeMiami}, \texttt{FakeFez}, and \texttt{FakeAachen} backends and evaluated on the physical IBM processors. Thus, ``IBM devices'' results refer to real-hardware inference.

\subsection{Architectural Feasibility Under Chiplet Constraints}

\begin{table}[t!]
\centering
\caption{Architectural characteristics of the evaluated \textsc{EnsembleCut} configurations.}
\label{tab:model_complexity}
\huge
\setlength{\tabcolsep}{4pt}
\begin{adjustbox}{max width=\linewidth}
\begin{tabular}{llrrrrrr}
\toprule
\textbf{Dataset} & \textbf{Model} & \textbf{Classical} & \textbf{Encoding} & \textbf{Rotation} & \textbf{CNOT} & \textbf{Meas.} & \textbf{Sub-} \\
        &       & \textbf{Params}    & \textbf{Ops}      & \textbf{Gates}    & \textbf{Gates} & \textbf{Ops}     & \textbf{circuits} \\
\midrule
\multirow{4}{*}{MNIST}
 & 5 qubits & $3985$ & $5$   & $10$  & $10$  & $5$   & $1$ \\
 & 12-5 cut & $9550$ & $30$  & $24$  & $24$  & $30$  & $6$ \\
 & Ens 3,4,5 & $9570$ & $12$  & $24$  & $24$  & $12$  & $3$ \\
 & Ens 8-3,10-4,12-5 & $23880$ & $88$ & $60$ & $60$ & $88$ & $23$ \\
\midrule
\multirow{4}{*}{\makecell{Fashion-\\MNIST}}
 & 5 qubits & $3985$ & $5$   & $10$  & $10$  & $5$   & $1$ \\
 & 12-5 cut & $9550$ & $30$  & $24$  & $24$  & $30$  & $6$ \\
 & Ens 4,4,5,4,5 & $17540$ & $22$  & $44$  & $44$  & $22$  & $5$ \\
 & Ens 8-4,9-4,10-5,11-4,12-5 & $39800$ & $135$ & $100$ & $100$ & $135$ & $31$ \\
\midrule
\multirow{4}{*}{Digits}
 & 7 qubits & $535$  & $7$   & $14$  & $14$  & $7$   & $1$ \\
 & 12-7 cut & $910$  & $28$  & $24$  & $24$  & $28$  & $4$ \\
 & Ens 5,5,7 & $1305$ & $17$  & $34$  & $34$  & $17$  & $3$ \\
 & Ens 8-5,10-5,12-7 & $2280$ & $73$ & $60$ & $60$ & $73$ & $13$ \\
\bottomrule
\end{tabular}
\end{adjustbox}
\end{table}

Table~\ref{tab:model_complexity} shows that circuit cutting enables logical QNNs to execute under substantially smaller per-chiplet qubit budgets, at the cost of additional subcircuits and circuit operations. A key observation is that heterogeneous ensemble configurations successfully support logical QNNs that would otherwise exceed the capacity of individual chiplets. For example, the MNIST configuration executes logical models of 8, 10, and 12 qubits on chiplets supporting only 3, 4, and 5 physical qubits, respectively. Likewise, the Fashion-MNIST and Digits benchmarks demonstrate that larger logical circuits can be mapped onto significantly smaller quantum devices through intra-model circuit cutting. Although this increases the number of generated subcircuits (e.g., up to 54 for the largest Fashion-MNIST configuration), every subcircuit satisfies the corresponding per-chiplet resource constraints. The additional subcircuits introduce measurement and classical processing overhead, which may limit scalability as the number of cuts increases. The computational costs associated with circuit cutting have been investigated in~\cite{marchisio2025cutting}. In \textsc{EnsembleCut}, parallel subcircuit execution and pipelining help mitigate the impact on execution latency and throughput, although they do not eliminate the underlying cutting overhead.

\begin{figure*}[t]
    \centering
    \includegraphics[width=\linewidth]{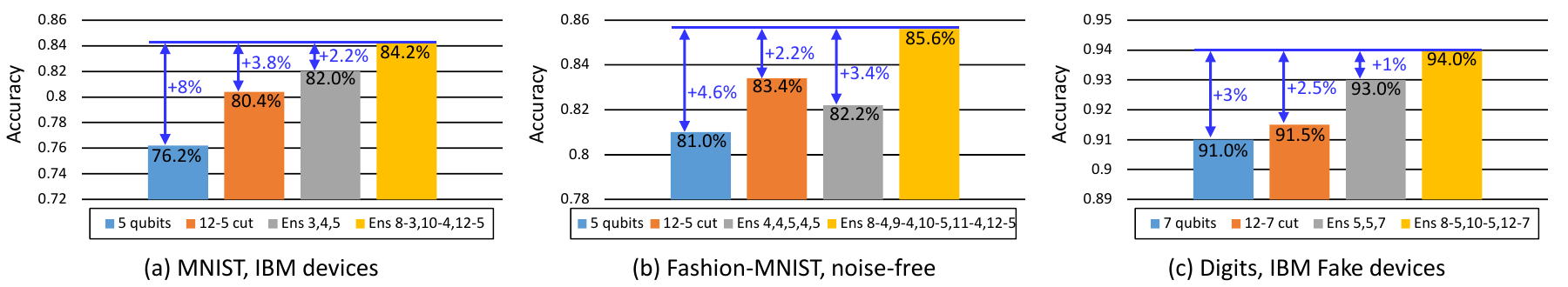}
    \caption{Prediction performance across the evaluated QNN configurations. We compare a conventional single QNN, a cut-aware single QNN, an uncut ensemble, and the proposed heterogeneous cut ensemble. The latter achieves the highest mean test accuracy across the three evaluated datasets while satisfying the corresponding per-chiplet qubit constraints. ``X-Y cut'' denotes a logical X-qubit model executed under a Y-qubit chiplet constraint; ``Ens'' denotes ensemble configurations.}
    \label{fig:ablation_ensemble} 
\end{figure*}

\subsection{Prediction Performance Across Configurations}

Figure~\ref{fig:ablation_ensemble} compares a conventional QNN, a cut-aware QNN, an uncut ensemble, and the proposed heterogeneous cut ensemble. Across all three datasets, the evaluated \textsc{EnsembleCut} configuration achieves the highest mean accuracy, reaching up to $8\%$ above the single-model baseline. The results suggest complementary roles for the two mechanisms: circuit cutting primarily enables larger logical models to execute under constrained qubit budgets, while ensemble aggregation can improve predictive performance by combining models with different logical sizes and resource configurations. The observed gains are therefore consistent with the additional model diversity provided by the cut ensemble, compared to with circuit cutting alone. However, since the evaluated configurations also differ in total model capacity, logical width, and ensemble composition, the current comparison does not isolate heterogeneity as the only cause of the accuracy improvement.

\subsection{Pipeline Execution Efficiency and Throughput}

\begin{table}[t]
\centering
\caption{Pipeline execution characteristics of the evaluated EnsembleCut configurations on IBM Quantum devices and hardware-calibrated FakeBackend simulators.}
\label{tab:pipeline_results}
\huge
\resizebox{\linewidth}{!}{%
\begin{tabular}{lccccccc}
\toprule
\textbf{Configuration}
& \textbf{Stages}
& \textbf{\makecell{Critical\\ Stage}}
& \textbf{\makecell{Pipeline\\ Interval\\ (s)}}
& \textbf{\makecell{Pipeline\\ Rate\\ (samples/s)}}
& \textbf{\makecell{Sequential\\ Time (s)}}
& \textbf{\makecell{Speedup\\ vs.\\ Sequential}} \\
\midrule
IBM Miami 8-3 & 10 & 9 & 6.71e-5 & 14.9K & 5.97e-4 & 8.89$\times$ \\
IBM Fez 10-4 & 7 & 6 & 2.06e-4 & 4.86K & 9.62e-4 & 4.67$\times$ \\
IBM Aachen 12-5 & 6 & 5 & 7.25e-5 & 13.8K & 3.77e-4 & 5.19$\times$ \\
\midrule
FakeAthensV2 8-5 & 4 & 2 & 8.08e-5 & 12.4K & 2.60e-4 & 3.22$\times$ \\
FakeManilaV2 10-5 & 5 & 3 & 1.18e-4 & 8.51K & 5.31e-4 & 4.52$\times$ \\
FakeCasablancaV2 12-7 & 4 & 2 & 1.55e-4 & 6.45K & 5.59e-4 & 3.61$\times$ \\
\bottomrule
\end{tabular}%
}
\end{table}

Table~\ref{tab:pipeline_results} evaluates the hardware-aware pipeline model. Since circuit execution time depends on both circuit characteristics and backend-specific compilation and timing parameters~\cite{ma2026understanding}, we evaluate real IBM devices and hardware-calibrated FakeBackend configurations; ideal simulation is excluded because it does not provide comparable hardware-aware timing information. The reported results capture transpiled quantum operation and inter-stage communication times, but exclude cloud queueing and job submission latency.

Across all evaluated backends, the generated pipelines contain between four and ten stages, depending on the logical circuit size and the resulting cut-induced decomposition. The proposed execution model achieves substantial throughput improvements over sequential execution, with measured speedups ranging from $3.22\times$ to $8.89\times$. The highest throughput is obtained for the IBM Miami configuration (14.9K samples/s), whereas deeper logical circuits mapped to larger chiplets naturally exhibit longer pipeline intervals due to increased transpiled circuit complexity. Overall, these results demonstrate that pipelining effectively amortizes the execution cost introduced by circuit cutting.

\begin{figure*}[t]
    \centering
    \includegraphics[width=\textwidth]{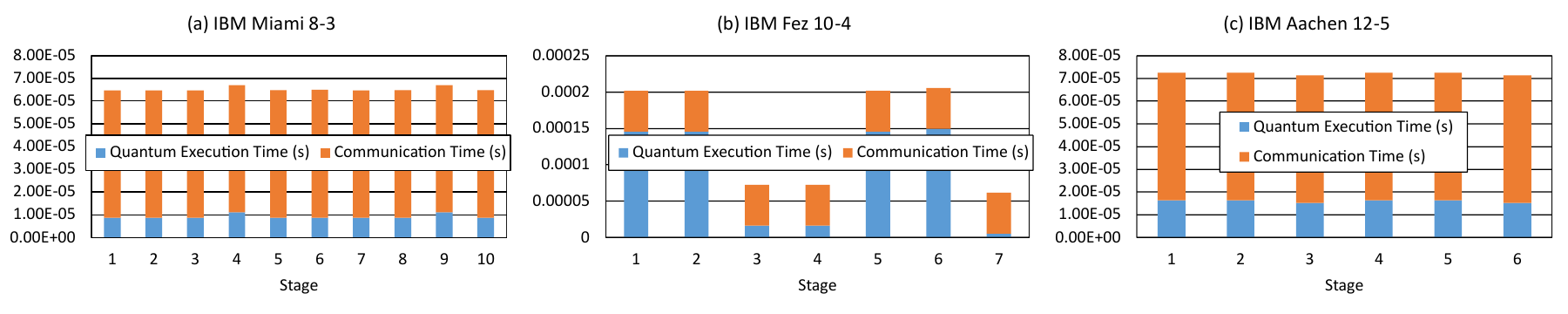}
    \caption{Per-stage execution-time decomposition of the proposed pipeline on IBM Quantum devices for the MNIST benchmark. Each stacked bar reports the retry-adjusted quantum execution and communication times associated with one pipeline stage. The tallest bar identifies the critical stage that determines the steady-state pipeline interval and overall throughput.}
    \label{fig:mnist_stage_timing}
\end{figure*}

\begin{figure*}[t]
    \centering
    \includegraphics[width=\textwidth]{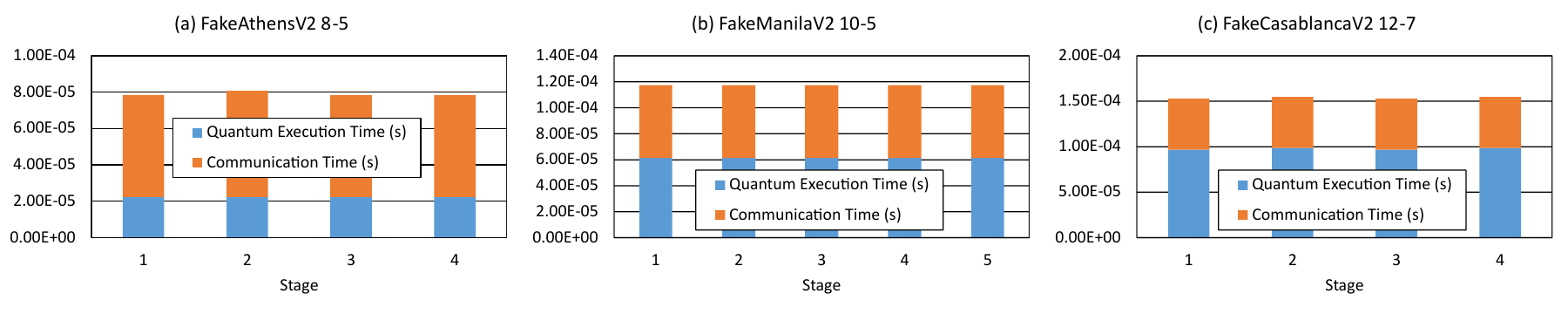}
    \vspace*{-15pt}
    \caption{Per-stage execution-time decomposition on heterogeneous IBM hardware-calibrated FakeBackend models for the Digits benchmark. Each stacked bar reports the retry-adjusted quantum execution and communication times associated with one pipeline stage. The tallest bar identifies the critical stage that determines the steady-state pipeline interval and overall throughput.}
    \label{fig:digits_stage_timing}
\end{figure*}

Figures~\ref{fig:mnist_stage_timing} and \ref{fig:digits_stage_timing} decompose the stage service times for real IBM and calibrated FakeBackend executions, respectively. In both cases, execution is imbalanced across stages because hardware-aware transpilation produces subcircuits with different operation counts and backend-dependent timing. Consequently, the slowest stage determines $T_{\mathrm{interval}}$ and steady-state throughput. Despite these hardware-dependent variations, the remaining stages can execute concurrently for different input samples, allowing substantial overlap throughout the pipeline. 

\subsection{Learning and Convergence Behavior}

\begin{figure}[t!]
    \centering
    \includegraphics[width=\linewidth]{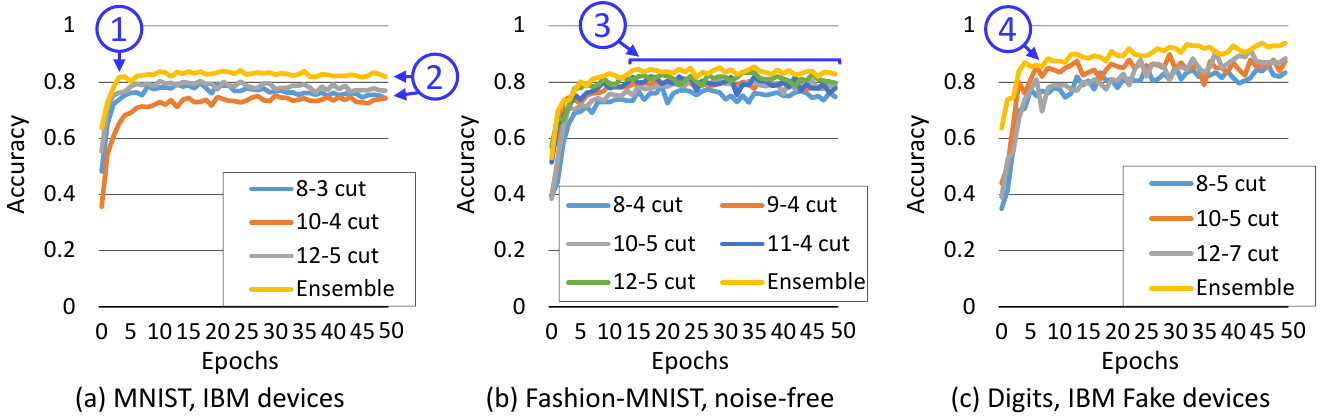}
\caption{Learning curves of the evaluated QNN configurations under heterogeneous quantum chiplets. Across the three benchmarks, the evaluated \textsc{EnsembleCut} configurations reach higher final test accuracy than the corresponding single cut-aware models and exhibit smoother empirical learning trajectories.}
\label{fig:results_ensemble}
\end{figure}

Figure~\ref{fig:results_ensemble} compares the learning trajectories of single cut-aware models and heterogeneous cut ensembles. Across all benchmarks, \textsc{EnsembleCut} converges to higher final accuracy with smoother trajectories. On real IBM hardware, the MNIST ensemble converges faster (pointer~\rpoint{1}) and reaches a higher, more stable accuracy (pointer~\rpoint{2}). A similar behavior appears for Fashion-MNIST under ideal simulation (pointer~\rpoint{3}) and Digits under heterogeneous FakeBackend noise (pointer~\rpoint{4}). The improvement arises from combining independently trained models with different logical sizes, cut patterns, and device characteristics. Their partially uncorrelated prediction errors are reduced through classical aggregation, allowing hardware heterogeneity to provide useful ensemble diversity.

\subsection{Discussion}

The experimental evaluation reveals four key insights regarding the proposed \textsc{EnsembleCut} framework. First, circuit cutting should be viewed as a key architectural component. By partitioning each ensemble member into resource-compliant subcircuits, logical QNNs that exceed the capacity of individual quantum chiplets can be executed without requiring larger monolithic quantum processors.

Second, heterogeneous chiplet deployment provides benefits beyond hardware compatibility. Assigning models with different logical qubit configurations to heterogeneous devices introduces multiple potential sources of ensemble diversity, including model width, cut configuration, and backend behavior. The present experiments do not isolate each source individually, but evaluate their combined effect. Across the evaluated configurations, the heterogeneous cut ensembles match or surpass the accuracy of the corresponding single-model baselines while respecting the per-device qubit constraints and retaining stable learning behavior across ideal, noisy-simulation, and real-device settings. This observation indicates that hardware heterogeneity, when combined with ensemble learning, can represent a source for improving generalization.

Third, the pipeline analysis demonstrates that the computational overhead introduced by circuit cutting can be substantially mitigated through stage-overlapped execution. Although circuit cutting increases the number of generated subcircuits, pipelining maintains high throughput by overlapping the execution of independent input samples across different pipeline stages, making the proposed architecture practical for larger logical QNNs.

Finally, the proposed methodology exposes several new optimization opportunities for electronic design automation. Instead of treating circuit cutting, chiplet orchestration, and pipeline execution independently, future quantum CAD tools can jointly optimize these design configurations under multiple objectives, including prediction accuracy, latency, sampling overhead, and quantum resource utilization.

Overall, \textsc{EnsembleCut} establishes a hardware-software co-design framework that uses heterogeneous quantum chiplets to overcome qubit limitations while improving learning performance and scalable near-term execution.

\section{Conclusion}

This paper presented \textsc{EnsembleCut}, a heterogeneous multi-chiplet framework for executing hybrid quantum neural networks under strict quantum resource constraints. The proposed methodology combines intra-model circuit cutting with heterogeneous ensemble learning, allowing logical QNNs to be distributed across multiple resource-constrained quantum chiplets while eliminating the need for coherent inter-chip quantum communication.

Experimental results on three image-classification benchmarks conducted on ideal and noisy simulators and on IBM Quantum hardware demonstrated that the proposed framework successfully executes logical QNNs beyond the capacity of individual chiplets, while the evaluated cut-ensemble configurations achieve higher prediction accuracy than the corresponding single-model baselines. Moreover, the framework maintains practical execution efficiency using a pipelined execution organization. These results indicate that heterogeneous quantum chiplet architectures constitute a viable direction for scaling near-term hybrid quantum machine learning systems.

Future work will investigate automated design-space exploration and multi-objective optimization algorithms that jointly determine circuit cut locations, chiplet assignments, and pipeline schedules to maximize prediction accuracy while minimizing execution latency and quantum resource utilization.

\section*{Acknowledgment}
This work was supported in part by the NYUAD Center for Quantum and Topological Systems (CQTS), funded by Tamkeen under the NYUAD Research Institute grant CG008.

\end{spacing}

\bibliographystyle{ieeetr}
\bibliography{main}

\end{document}